\documentclass[11pt]{article}

\usepackage[margin=1in]{geometry}
\usepackage{mathptmx}
\usepackage{graphicx}
\usepackage{amsmath}
\usepackage{booktabs}
\usepackage[authoryear,round]{natbib}
\usepackage{caption}
\usepackage{authblk}
\usepackage{indentfirst}
\usepackage{placeins}
\usepackage{lineno}
\usepackage{setspace}
\newif\ifdraft \draftfalse
\usepackage{xcolor}
\usepackage[hidelinks]{hyperref}
\definecolor{doiblue}{HTML}{0B5FA5}
\newcommand{\doilink}[1]{\href{https://doi.org/#1}{\textcolor{doiblue}{https://doi.org/#1}}}

\title{\bfseries A System Dynamics Model for Physical Limits on Recursive Self-Improvement\\in Artificial Intelligence}
\author{Syed Haseeb Shah}
\affil{Kyung Hee University}
\date{December 2026}

\ifdraft  \linenumbers \else  \fi
\makeatletter
\renewcommand{\@maketitle}{%
  \begin{center}%
    \setstretch{1}%
    {\large\@title\par}%
    \vskip 0.4em%
    {\normalsize\@author\par}%
    \vskip 0.1em%
    \vskip 0.3em%
    {\small \href{mailto:syedhaseebshah@khu.ac.kr}{\textcolor{doiblue}{syedhaseebshah@khu.ac.kr}} \enspace\textbar\enspace \href{https://quantumnovice.github.io}{\textcolor{doiblue}{quantumnovice.github.io}}\par}%
    \vskip 0.1em%
    {\small ORCID: \href{https://orcid.org/0000-0002-6745-191X}{\textcolor{doiblue}{0000-0002-6745-191X}} \enspace\textbar\enspace \href{https://scholar.google.com/citations?user=x\_Snh5IAAAAJ}{\textcolor{doiblue}{Google Scholar}}\par}%
    \vskip 0.3em%
    {\normalsize\@date\par}%
  \end{center}%
  \vskip 1.0em%
}
\makeatother

\begin{document}
\maketitle

\begin{abstract}
\noindent
Recursive self-improvement describes a system that applies its proficiency to raising its own performance.
A system dynamics model is used to examine whether such a loop could run away and how fast capability could grow.
The outcome depends on how much additional research a more capable system produces as computing power increases.
Growth stays finite if successive increases in computing power bring smaller research gains.
Runaway can occur if these gains stay constant, even when new discoveries become harder to make.
Existing data are not sufficient to decide between these cases.
With diminishing gains, a period of rapid growth has an estimated probability of 0.014 over 25 years and occurs mainly when investment in hardware rises with capability.
Growth in compute agrees with recorded training runs, but the effect of capability on research and investment has never been measured.
Such measurements would do the most to reduce the remaining uncertainty.
\\[4pt]
\end{abstract}

\section{Introduction}

Progress in artificial intelligence has come from larger training runs and from algorithms that use computation more efficiently.
Multilayer perceptrons gave way to convolutional networks, then to transformers and more recently to joint-embedding predictive architectures.
Models grew from millions to hundreds of billions of parameters over the same period and became useful in scientific work and professional writing \citep{wang2023,noy2023}.
Recursive self-improvement adds feedback to this progress, because a capable system could help to produce its successor.
Learned systems already support chip design, algorithm discovery and laboratory work \citep{mirhoseini2021,fawzi2022,romeraparedes2023,baird2022}.
These are defined tasks under human direction, and the open question is whether such contributions could accelerate progress as a whole.
The answer affects energy planning for data centres \citep{devries2023} and the design of rules for artificial intelligence \citep{goos2024}, since either could be overtaken by a short period of rapid change.

The loop is driven by greater capability, which can raise research output and attract investment in hardware.
It is also restrained, because new ideas become harder to find as knowledge accumulates \citep{bloom2020}, and computation requires energy that cannot be reduced below a physical minimum \citep{landi2021}.
Economic models describe the research side of this balance but usually omit physical limits, while studies of computation describe the limits without modelling growth.
It remains unclear which influence would restrain the loop and how much confidence the evidence allows.

This study represents research and physical limits in a single system dynamics model.
The loop is the cycle in which better systems improve research and attract hardware, which in turn produce better systems.
The study asks under what conditions this loop would run away, how likely a period of rapid gain is, and which physical limit would be reached earliest.
It also tests the assumptions of the model where data exist and states how far the results can be trusted.

\section{Literature review}

Evidence on recursive self-improvement is spread across physics, engineering, energy research and economics.
The review begins with the limits on hardware, continues with the evidence on research and ends with economic models of growth.
Thermodynamics sets the lowest possible energy cost of computing for conventional machines.
Erasing information releases a minimum amount of heat, known as the Landauer limit, which has been examined experimentally in quantum many-body systems \citep{aimet2025} and links computation to thermodynamics \citep{landi2021,chattopadhyay2025}.
Operations that must finish quickly cost more than this minimum \citep{konopik2023,wolpert2024,vanvu2022,shimizu2026,zhen2021bit}, and further costs arise from transmission, irreversible steps and precision \citep{hsieh2025,manzano2024,motta2025}.
This limit applies in thermal equilibrium, and an experiment with a micro-resonator achieved a lower erasure cost by using feedback control to hold the memory away from equilibrium \citep{dago2026}.
Quantum mechanics limits the speed of computation for a given energy \citep{ness2022,herb2024}, and reliable quantum computers need additional resources for error correction \citep{tremblay2022,xu2023qec}.
Present devices remain far above the minimum, which makes the pace of engineering progress more relevant than the limit itself.

That progress has become harder as silicon scaling slows \citep{cao2023,lee2025}.
Extreme-ultraviolet lithography has packed more transistors on a chip \citep{varnava2022}.
Atomically thin semiconductors \citep{pal2024,lan2026,kang2025,zhou2023} and three-dimensional stacking \citep{ghosh2024,ghosh2026,pendurthi2024,li2023,he2025,lam2026,zhao2026} offer further gains.
Other approaches change how computation is performed, including neuromorphic circuits \citep{schuman2022,renner2024}, in-memory computing \citep{rasch2023,jeon2021rectify,huang2026hd}, magnetoresistive memory \citep{jung2022}, optical networks \citep{wang2022optical} and cryogenic systems \citep{zota2024,youssefi2021,pintus2024,yin2026,bao2024}.
Most of these technologies are still at the laboratory stage, and their effect on large-scale training cannot yet be predicted.

Computation also depends on infrastructure that takes years to build.
Artificial intelligence already accounts for a noticeable share of data-centre electricity use \citep{devries2023}, water consumption varies with region and cooling technology \citep{jin2026}, and growing demand can affect competition in electricity markets \citep{esmaeilialiabadi2022}.
Power supply can restrict computation long before devices approach their physical minimum.
Evidence for the feedback comes from systems that already contribute to research.
Machine learning has planned chip layouts \citep{mirhoseini2021}, discovered algorithms \citep{fawzi2022,romeraparedes2023} and supported work in biology, chemistry and materials science \citep{xu2021,wang2023,baird2022,bayley2024}.
These advances have also raised concern about risk and governance \citep{bengio2024,goos2024}.
They show that artificial intelligence can assist research but do not measure how much total research output rises as capability improves.

Economic research measures the influence that works against this feedback.
\citet{bloom2020} show that maintaining constant growth in the United States has required research effort to double once in 13 years.
Algorithms improve unevenly, although for large problems many families of algorithms have matched or exceeded the gains from hardware \citep{sherry2021}.
Language models have improved much faster, as the capability of open models per parameter has doubled about once in 3.5 months \citep{xiao2025}.
\citet{nordhaus2021} tested for an economic singularity, meaning growth without limit, and found that it is not near.
The benefits of automation depend on the tasks affected and on labour markets \citep{acemoglu2022,leduc2024}, and new technologies spread slowly because they need complementary investment \citep{brynjolfsson2021,benhabib2021}.
Generative systems raise productivity in specific tasks \citep{noy2023}, but their wider effect is still debated \citep{jones2026,bryan2026}.

Economic models also describe how artificial intelligence could change growth itself.
\citet{besiroglu2024} estimate that research based on deep learning depends more heavily on capital than conventional research, which links the pace of discovery to investment in computing.
\citet{jones2024} weighs faster growth, including a possible singularity, against the risk of catastrophe.
These studies treat computing as an economic input and do not represent its physical limits.
A connection between the physical and economic evidence is needed, because a physical limit may otherwise be mistaken for protection against runaway when it does no more than delay progress.
The largest gap in the measurements is the response of research and investment to capability.
The present model treats these responses as uncertain and tests how strongly the conclusions depend on them.

\section{Methodology}

\begin{figure}[!htbp]
\centering
\includegraphics[width=0.8\textwidth]{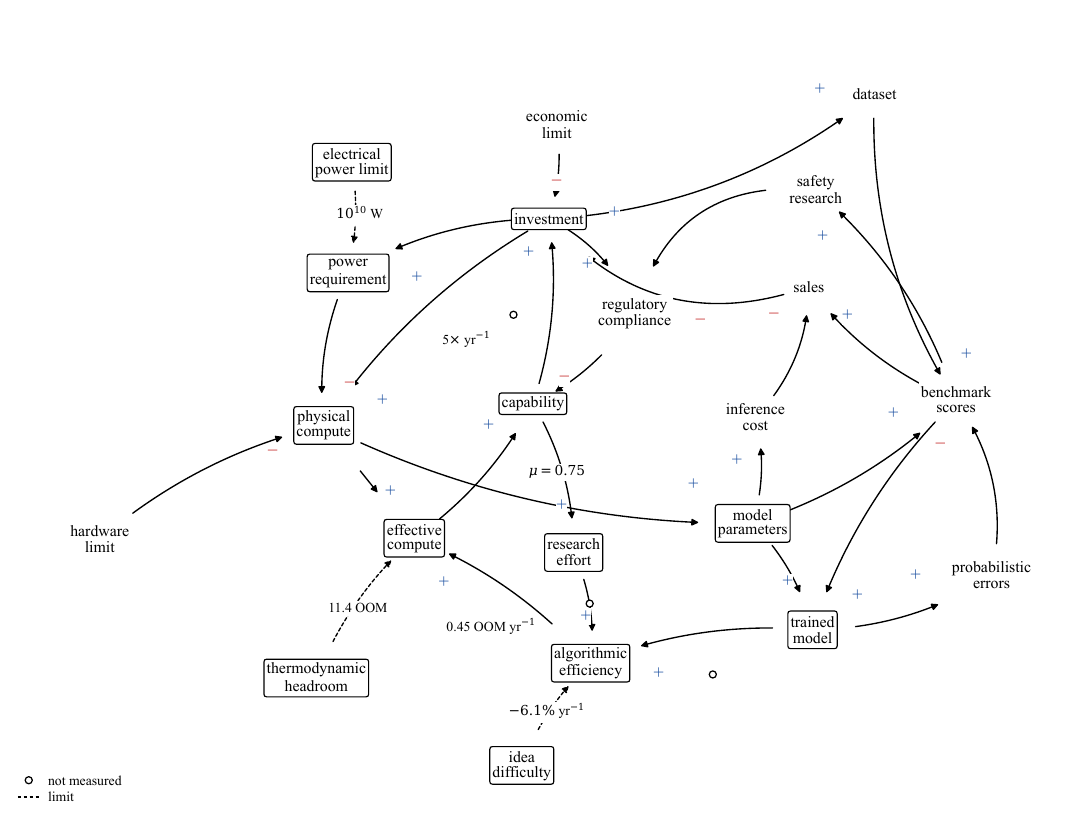}
\caption{Causal loop structure of recursive self-improvement.}
\label{fig:cld}
\end{figure}

The loop is described by differential equations for the quantities that accumulate over time.
Physical compute is the number of operations available to a training run and is limited by hardware and power.
Algorithmic efficiency is the amount achieved with those operations and is limited by the difficulty of new discoveries.
Their combined effect is called effective compute and serves as the measure of capability.
Capability drives the loop through research and investment, as shown in Fig.~\ref{fig:cld}.
Better systems improve research, which produces better algorithms, and they attract investment, which buys more hardware.
Growth is restrained by the difficulty of discovery, by power supply and by the energy cost of computation.
Boxed variables in the diagram enter the equations, and the others are held constant because their response to capability has not been measured.

All quantities are expressed in orders of magnitude relative to the frontier training run at the start of 2026.
The trend in runs recorded since 2018 places this run at $4.7\times10^{26}$ operations.
An increase of one order of magnitude, abbreviated as OOM, is a tenfold increase.
Human research responds to effective compute, and automated research responds to physical compute because a trained system must run on hardware.
The equations for both forms of the model are shown in Table~\ref{tab:spec}.

Damping is the rate at which new improvements become harder to find.
The return exponent measures the strength of the feedback, and a loop with a value above one is called superlinear.
The form of the research response determines whether runaway is possible.
The diminishing form assumes that research output rises with the logarithm of effective compute, which means that successive tenfold increases bring smaller relative gains.
Damping then always outweighs the feedback in the long run, and growth stays finite at all finite times.
Without damping, growth diverges when the return exponent exceeds one and people retain a share of the research.
The constant form assumes that a tenfold increase in effective compute always raises research output by the same percentage, as is common in growth economics.
Runaway then becomes possible despite damping if this response, multiplied by the returns to scale, exceeds the damping coefficient.
Both forms are examined because no available data can decide between them.

Parameter values are taken from measurements where these exist and from broad assumed ranges elsewhere, as shown in Table~\ref{tab:params}.
Damping is derived from 11 estimates of declining research productivity in \citet{bloom2020}, which average 6.13 per cent per year with a standard deviation of 1.89.
Estimates that attribute the progress of the whole semiconductor industry to one or two firms were excluded, and including them would strengthen the damping.
The conversion assumes that algorithm research becomes harder in the same way as research in other fields.
The growth of compute is close to the trend in recorded training runs.
The growth of algorithms follows an Epoch AI estimate that the computation needed for a fixed performance halves in about eight months.
The research response, research gain, investment response and automated share are assumptions, because none of them has been measured.

\begin{table}[!htbp]
\centering
\caption{Model parameters and their effect on the loop.}
\label{tab:params}
\begin{tabular}{c l l l l l}
\toprule
Symbol & Quantity & Effect & Unit & Range & Value \\
\midrule
$\beta$ & Damping & limits & OOM$^{-1}$ & 0.031--0.096 & 0.059 \\
$q$ & Compute ceiling & limits & OOM & 1.83--11.37 & 2.82 \\
$\lambda$ & Returns to scale & limits & -- & 0.25--1.00 & 0.75 \\
$\mu$ & Research response & accelerates & -- & 0.50--1.50 & 0.75 \\
$x$ & Research gain & accelerates & -- & 0.05--1.50 & 0.50 \\
$y$ & Investment response & accelerates & -- & 0.00--1.50 & 0.50 \\
$g_c$ & Compute growth & accelerates & OOM yr$^{-1}$ & 0.30--1.00 & 0.699 \\
$g_a$ & Algorithm growth & accelerates & OOM yr$^{-1}$ & 0.253--0.803 & 0.452 \\
$s$ & Automated share & mixed & -- & 0.00--1.00 & 0.50 \\
\bottomrule
\end{tabular}
\end{table}

The ceiling on compute depends on energy per operation and on available power.
Accelerators are assumed to use $10^{-12}$\,J per operation, compared with a Landauer limit of $2.871\times10^{-21}$\,J at 300\,K.
A single campaign is assumed to draw $10^{10}$\,W for one year.
These values allow compute to grow by 2.82 orders of magnitude at present efficiency and by 11.37 at the Landauer limit.
Uncertainty is represented by drawing parameter sets from triangular distributions over the ranges adopted and simulating them for 25 years.
A run enters rapid gain when its effective compute grows by at least five orders of magnitude per year.
A variance-based sensitivity analysis identifies the parameters that influence the peak growth rate most strongly.
Projections begin in 2026 and appear as dotted lines in the figures.
Solid lines before 2026 in the simulated trajectories and limits extend the assumed rates backwards and are not observations.

Validation begins with the equations and then compares the model with recorded data.
The numerical solution is tested by halving the time step, by repeating the sampling, and by comparing special cases with exact answers.
A separate program based on a different numerical method then recalculates the main results.
The growth rate of compute is tested against the \href{https://epoch.ai/data/ai-models}{Epoch AI} records of frontier training runs, shared under a CC BY 4.0 licence, using runs from 2010 to 2020 to predict those from 2021 to 2026.
The division of the data and the criteria for success were fixed before any growth rate was calculated.
The starting level is not part of this test, because it is estimated from data that include the later runs.
The research and investment responses cannot be validated in this way, because no record of a self-improving system exists.

\section{Results}

\begin{figure}[!htbp]
\centering
\includegraphics[width=0.9\textwidth]{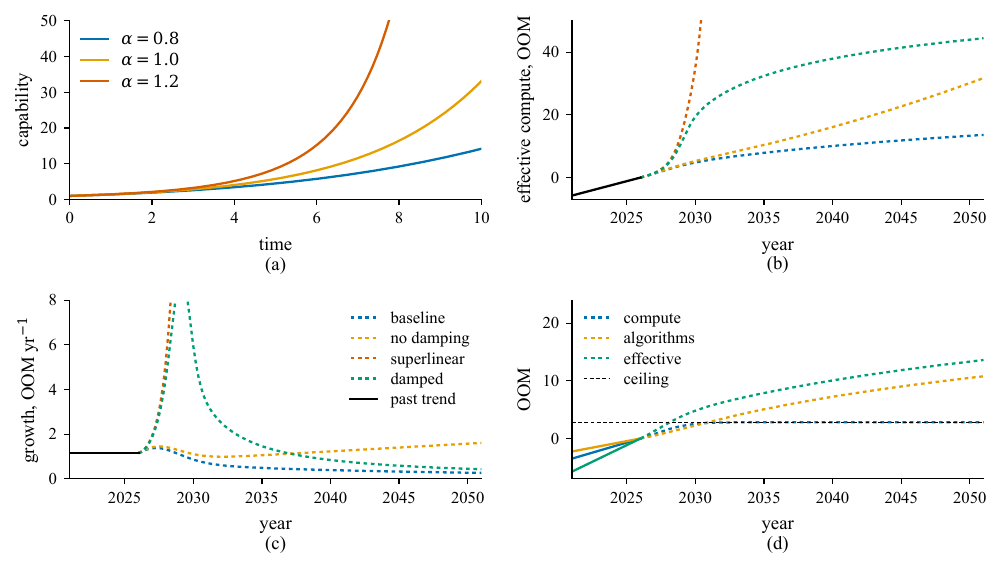}
\caption{Simulated scenarios.}
\label{fig:dynamics}
\end{figure}

\begin{figure}[!htbp]
\centering
\includegraphics[width=0.9\textwidth]{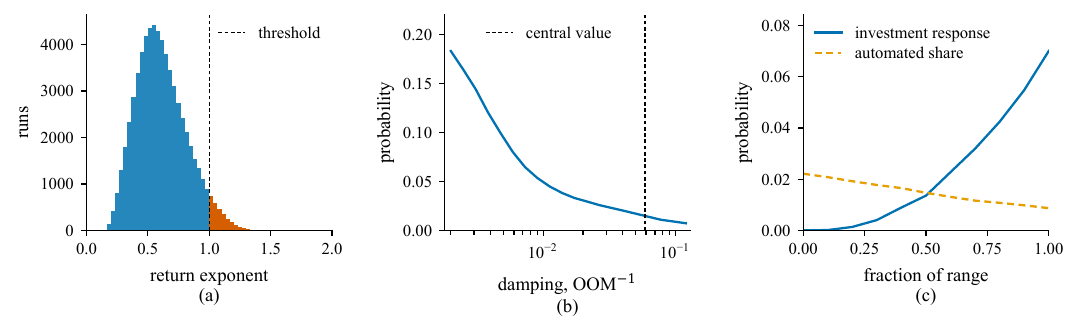}
\caption{Return exponent and probability of rapid gain.}
\label{fig:prob}
\end{figure}

Damping decides whether strong feedback ends in runaway or in a temporary surge, as shown in Fig.~\ref{fig:dynamics}.
Strong returns without damping lead to runaway within seven years, and adding damping slows the same acceleration after a few years.
The damped and undamped paths differ by less than a tenth during the initial two years, which means that early growth would not reveal which path is being followed.
The absence of runaway with damping is a consequence of the assumed research response and cannot be treated as a finding about the real world.
A constant research response reverses the conclusion, as shown in Table~\ref{tab:runaway}.
Runaway is rare when a tenfold increase in effective compute raises research output by 12 per cent, but it occurs in most runs when the increase is 58 per cent.
At the central parameter values, the critical response is approximately 20 per cent.
Stronger estimates of damping raise this value to 67 per cent for the semiconductor record and to more than fourfold for recent artificial intelligence research.
The available evidence is too weak to place the real response above or below these limits, and runaway can neither be excluded nor predicted.
Rapid gain is possible even when diminishing research gains and damping keep growth finite, as shown in Table~\ref{tab:prob}.
More than half of these cases have a return exponent of one or less, as shown in Fig.~\ref{fig:prob}.
They arise through investment, because hardware can expand quickly without waiting for new discoveries.
Rapid gain almost disappears when the investment response is removed, falling from 911 runs to 2.
The implication is that a sudden acceleration could begin with spending on hardware while research itself still progresses normally.

\begin{table}[!htbp]
\centering
\caption{Probability of runaway under a constant research response.}
\label{tab:runaway}
\begin{tabular}{l l l l}
\toprule
Rise in research output, \% & Condition met & Within 25 years & Within 100 years \\
\midrule
12 & 0.025 & 0 & 0.002 \\
26 & 0.599 & 0.160 & 0.437 \\
58 & 0.979 & 0.881 & 0.958 \\
100 & 1.000 & 0.987 & 0.998 \\
216 & 1.000 & 1.000 & 1.000 \\
\bottomrule
\end{tabular}
\end{table}

\begin{table}[!htbp]
\centering
\caption{Results of the simulations.}
\label{tab:prob}
\begin{tabular}{l l l}
\toprule
Quantity & Unit & Value \\
\midrule
Sampled parameter sets & -- & 65536 \\
Probability that the return exponent exceeds one & -- & 0.044 \\
Probability of rapid gain & -- & 0.014 \\
Probability of rapid gain in those runs & -- & 0.140 \\
Median return exponent & -- & 0.59 \\
Median peak growth & OOM yr$^{-1}$ & 1.90 \\
Mean onset of rapid gain & yr & 1.72 \\
Median growth in effective compute over 25 years & OOM & 17.95 \\
\bottomrule
\end{tabular}
\end{table}

The sensitivity analysis identifies the research response, the hardware ceiling and the investment response as the main influences on peak growth.
The research and investment responses have never been measured directly, which means that the probability of rapid gain reflects the ranges assumed for them.
Damping has little influence within its published range, but removing it raises the probability to 0.270.
The existence of declining productivity is more important than its exact rate.
Greater automation lowers the probability from 0.022 to 0.009, but this follows from the assumption that automated research is limited by hardware.
The probability would rise to 0.070 if algorithms improved as fast as the capability per parameter reported by \citet{xiao2025}, a rate above the range adopted here.

\begin{figure}[!htbp]
\centering
\includegraphics[width=0.9\textwidth]{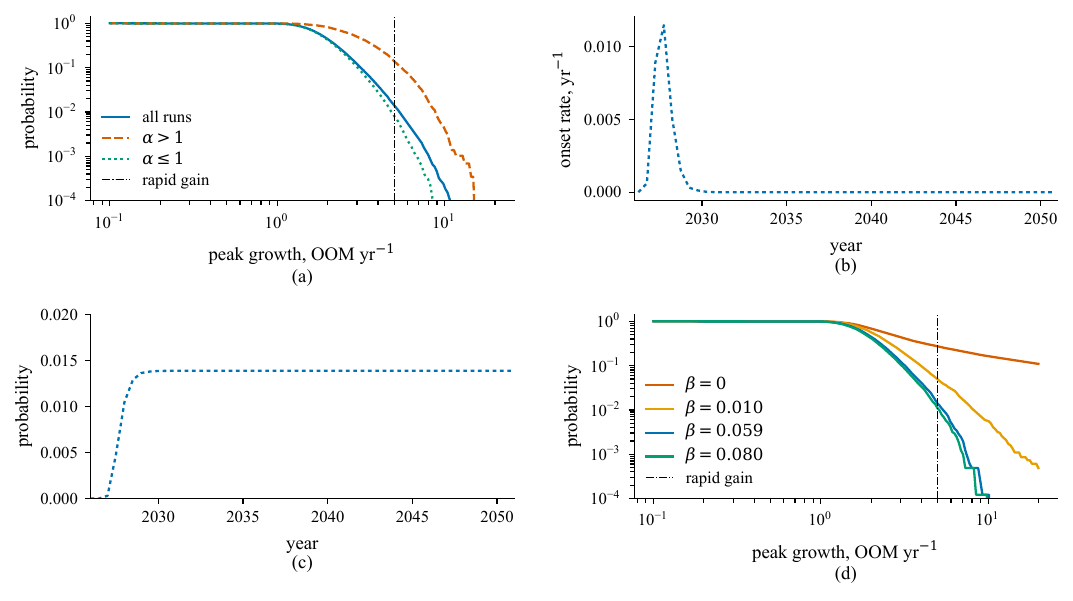}
\caption{Probability and timing of rapid gain.}
\label{fig:hazard}
\end{figure}

The probability also depends on the growth rate used to define rapid gain, as shown in Fig.~\ref{fig:hazard}.
Growth of two orders of magnitude per year occurs in 44 per cent of the runs, but growth of ten occurs in 0.02 per cent.
Probabilities can be compared if they refer to the same rate and period.
The onset rate is the chance that a run enters rapid gain in a given year when it has not done so before.
It rises during the initial two years as capability attracts investment and hardware expands far below its ceiling.
It then falls to zero by about 2030, because hardware approaches the ceiling and the investment feedback loses its effect.
The total probability stops rising at the same time, which means that a run without early acceleration remains slow afterwards.
The model omits construction delays, and the real onset would probably be later and less frequent.

\begin{figure}[!htbp]
\centering
\includegraphics[width=0.9\textwidth]{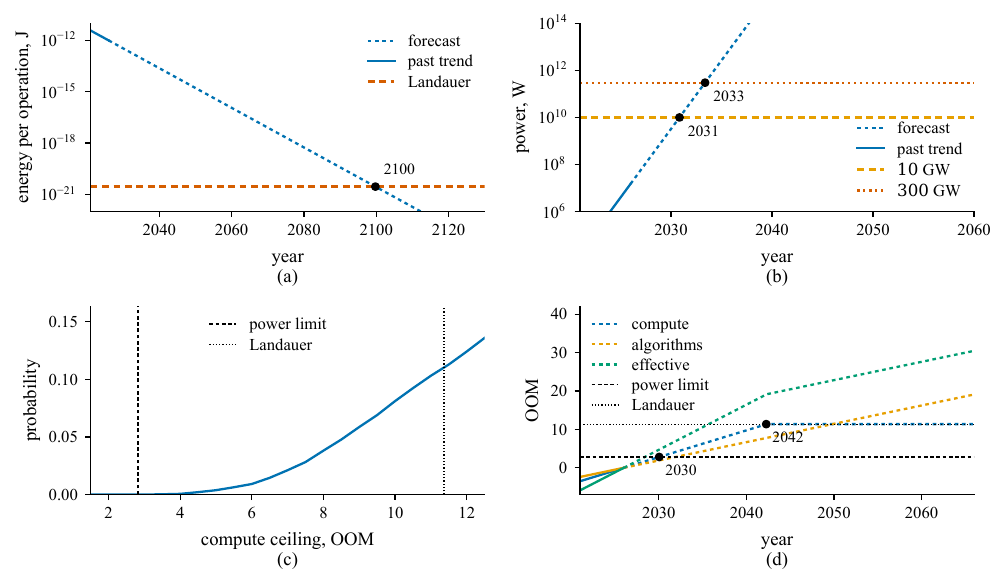}
\caption{Physical limits on computation.}
\label{fig:limits}
\end{figure}

A complete freeze on physical compute delays a gain of ten orders of magnitude by a median of 18.0 years, compared with an arrival after 7.3 years without it.
The freeze stops hardware growth and the investment feedback, but algorithms continue to improve.
This result represents the greatest delay the model allows, since a real restriction would be partial.
Power supply would become restrictive long before the thermodynamic limit is reached, as shown in Fig.~\ref{fig:limits}.
The model reaches the assumed power limit in about 2031.
Raising that limit thirtyfold would postpone it by less than three years, because demand grows exponentially.
The date of the thermodynamic limit is far less certain, since it assumes that hardware will continue to improve at the present rate for more than seven decades.

\begin{figure}[!htbp]
\centering
\includegraphics[width=0.9\textwidth]{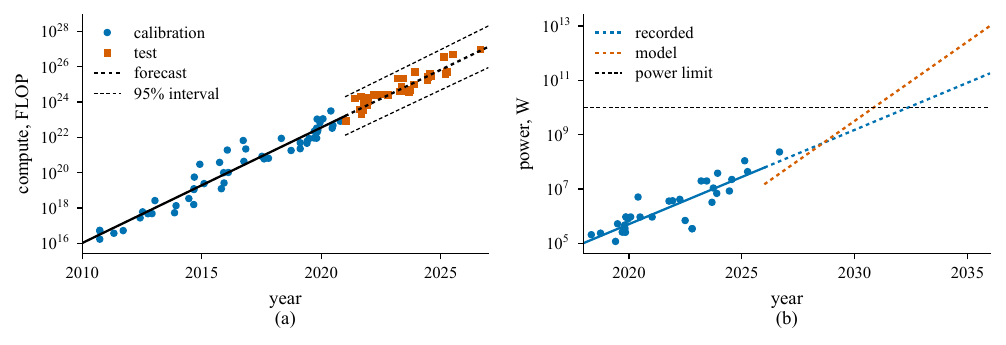}
\caption{Recorded training runs and model projections.}
\label{fig:epoch}
\end{figure}

The recorded training runs support the assumed growth in compute, as shown in Fig.~\ref{fig:epoch}.
Growth estimated from the earlier runs predicted the later ones accurately, and the result holds for the other divisions of the data in Table~\ref{tab:epoch}.
The model represents power use less accurately, because recorded power is about four times the modelled value at the start of 2026 but grows more slowly.
The recorded trend would reach the power limit in 2032, more than a year after the model, which shows how uncertain this date is.
The reliability of the results consequently varies, as shown in Table~\ref{tab:trust}.
The separate program reproduced the main results, and the special cases matched their exact answers.
Growth in compute has been tested against observations, although Epoch AI classes 15 of the 85 estimates as speculative.
The comparison between scenarios is useful for understanding the loop, but the probabilities and dates depend on untested assumptions.
No confidence can be placed in a claim that runaway is impossible.

\begin{table}[!htbp]
\centering
\caption{Accuracy of the compute forecast.}
\label{tab:epoch}
\begin{tabular}{l l l l l}
\toprule
Data up to & Runs predicted & Forecast, OOM yr$^{-1}$ & Recorded, OOM yr$^{-1}$ & Error, OOM \\
\midrule
2017 & 54 & 0.72 & 0.69 & 0.61 \\
2018 & 52 & 0.70 & 0.70 & 0.51 \\
2019 & 39 & 0.65 & 0.65 & 0.39 \\
2020 & 34 & 0.65 & 0.64 & 0.37 \\
2021 & 24 & 0.66 & 0.63 & 0.35 \\
2022 & 19 & 0.67 & 0.68 & 0.38 \\
\bottomrule
\end{tabular}
\end{table}

\begin{table}[!htbp]
\centering
\caption{Reliability of the main results.}
\label{tab:trust}
\begin{tabular}{l l l}
\toprule
Result & Evidence & Reliability \\
\midrule
Numerical accuracy & exact cases and separate program & high \\
Compute growth to 2026 & 34 later training runs & high \\
Order of the physical limits & measured energy and power & moderate \\
Role of investment & model comparison & moderate \\
Year of the power limit & recorded and modelled power disagree & low \\
Probability of rapid gain & assumed ranges & low \\
Year of rapid gain & no construction delays & low \\
Exclusion of runaway & reversed by the constant form & none \\
\bottomrule
\end{tabular}
\end{table}

\FloatBarrier

\section{Discussion}

The model can be read by policy makers as a machine with engines and brakes.
The research engine runs because better systems help to build better systems.
The investment engine runs because better systems attract money that buys more hardware.
The brakes are the rising difficulty of discovery and the limited supply of hardware and power.
Policy can slow an engine or strengthen a brake, and the simulations suggest what to expect in either case.
Runaway should be treated as an open risk, because the model shows neither that it will happen nor that it cannot.
The deciding factor is whether better systems keep raising research output at the same rate or bring smaller gains over time.
Public research bodies could measure this by comparing similar projects carried out with systems of different capability and by recording the staff, computing time and funding used.
Measurement should begin early, because paths that slow down and paths that run away look alike at the start of the simulations.

Spending on hardware offers the clearest early warning in the model.
Rapid gain almost vanished from the simulations when investment no longer responded to capability.
A sharp rise in spending on data centres and chips after an advance in capability would deserve attention.
Regular reports on planned data centres, chip purchases and installed capacity would make such changes visible and would supply evidence that the model lacks.
Restrictions on hardware can buy time but cannot replace oversight.
Better algorithms continue to raise capability on existing hardware, which gradually weakens any rule based on a fixed amount of computation.
Such thresholds need regular review, and the time gained should be used to improve testing.
Real restrictions would probably achieve less than the simulated freeze, because the model leaves out cost, evasion and the added incentive to improve algorithms.

Electricity supply is a brake that public decisions can release.
New power stations and grid connections allow the investment engine to run for longer.
Approval of large connections should consider the pace of artificial intelligence as well as the effect on the grid.
The thermodynamic limit is too distant to guide such decisions.
Preparing for rapid change is more useful than predicting its date, because the projected years are too uncertain to serve as deadlines.
Acceleration in the model usually begins early, before slow institutions could respond.
Reporting duties and response plans should be agreed in advance and triggered by warning signs.

\section{Conclusion}

Whether a self-improving system could run away depends on how research responds to growing capability.
Growth stays bounded if successive improvements in capability bring smaller research gains while discovery continues to get harder.
Runaway becomes possible if these gains stay constant, and present evidence cannot decide between the outcomes.
Limits on hardware and limits on ideas act on different parts of the loop.
A hardware ceiling ends the growth of physical compute, but algorithms continue to improve, and strong research feedback can still diverge beneath such a ceiling.
Damping can turn the same feedback into a surge that later slows, although the paths look similar at the beginning.
Restricting hardware can thus delay progress without removing the possibility of runaway, and bounded growth can still be fast enough to challenge institutions.

The model explains how these influences interact more reliably than it predicts dates or probabilities.
It represents capability as a single quantity, simplifies social and commercial responses, and assumes that past trends continue.
Growth in compute agrees with observations, but the feedback at the centre of the loop has not been measured.
Direct measurement of the research and investment responses would provide the strongest test of these conclusions.

\appendix
\renewcommand{\thesection}{Appendix \Alph{section}.}
\renewcommand{\thetable}{A\arabic{table}}
\setcounter{table}{0}
\section{Model equations}

The main equations describe the growth of physical compute and algorithmic efficiency, as shown in Table~\ref{tab:spec}.
The research, automated and investment multipliers express how strongly capability raises both kinds of growth.
The reduced form keeps the terms that dominate at high capability and yields the return exponent.
In the constant form, the response states how many orders of magnitude research output gains when effective compute rises by one order of magnitude.
Algorithms then speed up their own growth by this response multiplied by the returns to scale, and damping slows it.
Runaway follows when the former is larger and people perform part of the research, since automated research is limited by hardware.

\begin{table}[!htbp]
\centering
\caption{Model equations.}
\label{tab:spec}
\begin{tabular}{l l}
\toprule
Governs & Relation \\
\midrule
Physical compute      & $\mathrm{d}c/\mathrm{d}t = g_c\,v\,(1 - c/q)$ \\
Investment multiplier & $v = 1 + y\,e^{\mu}$ \\
Algorithmic efficiency & $\mathrm{d}a/\mathrm{d}t = g_a\,[(1-s)\,r^{\lambda} + s\,z^{\lambda}]\,10^{-\beta a}$ \\
Research multiplier   & $r = 1 + x\,e^{\mu}$ \\
Automated multiplier  & $z = 1 + x\,c^{\mu}$ \\
Effective compute     & $e = \min(c, q) + a$ \\
Reduced form          & $\mathrm{d}a/\mathrm{d}t \sim k\,a^{\alpha}\,10^{-\beta a}$ \\
Return exponent       & $\alpha = \mu\lambda$ \\
Scale constant        & $k = g_a\,(1-s)\,x^{\lambda}$ \\
Growth-rate maximum   & $a_{m} = \alpha/(\beta\ln 10)$ \\
Time to divergence, no damping & $t_{d} = a_0^{1-\alpha}/[(\alpha-1)k]$ \\
\midrule
Constant research response & $\theta$ \\
Research multiplier, constant form & $\log_{10} r = \theta e$ \\
Automated multiplier, constant form & $\log_{10} z = \theta c$ \\
Runaway condition, constant form & $\lambda\theta > \beta$, $s < 1$ \\
\bottomrule
\end{tabular}
\end{table}

\singlespacing\small\setlength{\bibsep}{2pt}


\begin{thebibliography}{99}
\setlength{\itemsep}{3pt}

\bibitem[Acemoglu \& Restrepo(2022)]{acemoglu2022} Acemoglu, D., \& Restrepo, P. (2022). Tasks, automation, and the rise in U.S. wage inequality. \textit{Econometrica}, \textit{90}(5), 1973--2016. \doilink{10.3982/ecta19815}

\bibitem[Aimet et~al.(2025)]{aimet2025} Aimet, S., Tajik, M., Tournaire, G., Schüttelkopf, P., Sabino, J., Sotiriadis, S., Guarnieri, G., Schmiedmayer, J., \& Eisert, J. (2025). Experimentally probing Landauer's principle in the quantum many-body regime. \textit{Nature Physics}, \textit{21}(8), 1326--1331. \doilink{10.1038/s41567-025-02930-9}

\bibitem[Baird \& Sparks(2022)]{baird2022} Baird, S.~G., \& Sparks, T.~D. (2022). What is a minimal working example for a self-driving laboratory?. \textit{Matter}, \textit{5}(12), 4170--4178. \doilink{10.1016/j.matt.2022.11.007}

\bibitem[Bao et~al.(2024)]{bao2024} Bao, Z., Li, Y., Wang, Z., Wang, J., Yang, J., Xiong, H., Song, Y., Wu, Y., Zhang, H., \& Duan, L. (2024). A cryogenic on-chip microwave pulse generator for large-scale superconducting quantum computing. \textit{Nature Communications}, \textit{15}(1). \doilink{10.1038/s41467-024-50333-w}

\bibitem[Bayley et~al.(2024)]{bayley2024} Bayley, O., Savino, E., Slattery, A., \& Noël, T. (2024). Autonomous chemistry: Navigating self-driving labs in chemical and material sciences. \textit{Matter}, \textit{7}(7), 2382--2398. \doilink{10.1016/j.matt.2024.06.003}

\bibitem[Bengio et~al.(2024)]{bengio2024} Bengio, Y., Hinton, G., Yao, A., Song, D., Abbeel, P., Darrell, T., Harari, Y.~N., Zhang, Y.~Q., Xue, L., Shalev-Shwartz, S., Hadfield, G., Clune, J., Maharaj, T., Hutter, F., Baydin, A.~G., McIlraith, S., Gao, Q., Acharya, A., Krueger, D., \ldots\ Mindermann, S. (2024). Managing extreme AI risks amid rapid progress. \textit{Science}, \textit{384}(6698), 842--845. \doilink{10.1126/science.adn0117}

\bibitem[Benhabib et~al.(2021)]{benhabib2021} Benhabib, J., Perla, J., \& Tonetti, C. (2021). Reconciling models of diffusion and innovation: A theory of the productivity distribution and technology frontier. \textit{Econometrica}, \textit{89}(5), 2261--2301. \doilink{10.3982/ecta15020}

\bibitem[Besiroglu et~al.(2024)]{besiroglu2024} Besiroglu, T., Emery-Xu, N., \& Thompson, N. (2024). Economic impacts of AI-augmented R\&D. \textit{Research Policy}, \textit{53}(7), 105037. \doilink{10.1016/j.respol.2024.105037}

\bibitem[Bloom et~al.(2020)]{bloom2020} Bloom, N., Jones, C.~I., Van Reenen, J., \& Webb, M. (2020). Are ideas getting harder to find?. \textit{American Economic Review}, \textit{110}(4), 1104--1144. \doilink{10.1257/aer.20180338}

\bibitem[Bryan(2026)]{bryan2026} Bryan, K.~A. (2026). The economic impacts of artificial intelligence: A multidisciplinary, multi-book review. \textit{Journal of Economic Literature}, \textit{64}(1), 281--300. \doilink{10.1257/jel.20251799}

\bibitem[Brynjolfsson et~al.(2021)]{brynjolfsson2021} Brynjolfsson, E., Rock, D., \& Syverson, C. (2021). The productivity J-Curve: How intangibles complement general purpose technologies. \textit{American Economic Journal: Macroeconomics}, \textit{13}(1), 333--372. \doilink{10.1257/mac.20180386}

\bibitem[Cao et~al.(2023)]{cao2023} Cao, W., Bu, H., Vinet, M., Cao, M., Takagi, S., Hwang, S., Ghani, T., \& Banerjee, K. (2023). The future transistors. \textit{Nature}, \textit{620}(7974), 501--515. \doilink{10.1038/s41586-023-06145-x}

\bibitem[Chattopadhyay et~al.(2025)]{chattopadhyay2025} Chattopadhyay, P., Misra, A., Pandit, T., \& Paul, G. (2025). Landauer principle and thermodynamics of computation. \textit{Reports on Progress in Physics}, \textit{88}(8), 086001. \doilink{10.1088/1361-6633/add6b3}

\bibitem[Dago \& Bellon(2026)]{dago2026} Dago, S., \& Bellon, L. (2026). Shifting erasure cost below the Landauer bound with a demon-biased thermal bath. \textit{Physical Review Letters}, \textit{137}(14). \doilink{10.1103/rw6w-bskc}

\bibitem[de Vries(2023)]{devries2023} de Vries, A. (2023). The growing energy footprint of artificial intelligence. \textit{Joule}, \textit{7}(10), 2191--2194. \doilink{10.1016/j.joule.2023.09.004}

\bibitem[Esmaeili Aliabadi \& Chan(2022)]{esmaeilialiabadi2022} Esmaeili Aliabadi, D., \& Chan, K. (2022). The emerging threat of artificial intelligence on competition in liberalized electricity markets: A deep Q-network approach. \textit{Applied Energy}, \textit{325}, 119813. \doilink{10.1016/j.apenergy.2022.119813}

\bibitem[Fawzi et~al.(2022)]{fawzi2022} Fawzi, A., Balog, M., Huang, A., Hubert, T., Romera-Paredes, B., Barekatain, M., Novikov, A., R. Ruiz, F.~J., Schrittwieser, J., Swirszcz, G., Silver, D., Hassabis, D., \& Kohli, P. (2022). Discovering faster matrix multiplication algorithms with reinforcement learning. \textit{Nature}, \textit{610}(7930), 47--53. \doilink{10.1038/s41586-022-05172-4}

\bibitem[Ghosh et~al.(2026)]{ghosh2026} Ghosh, S., Venkatram, P., Ravichandran, H., Nair, R.~T., Sun, Y., Ding, L., Chen, C., Redwing, J.~M., Yang, Y., \& Das, S. (2026). Monolithic three-dimensional integration of heterogeneous electronics for self-powered sensing and processing. \textit{Nature Electronics}, \textit{9}(7), 775--787. \doilink{10.1038/s41928-026-01624-1}

\bibitem[Ghosh et~al.(2024)]{ghosh2024} Ghosh, S., Zheng, Y., Zhang, Z., Sun, Y., Schranghamer, T.~F., Sakib, N.~U., Oberoi, A., Chen, C., Redwing, J.~M., Yang, Y., \& Das, S. (2024). Monolithic and heterogeneous three-dimensional integration of two-dimensional materials with high-density vias. \textit{Nature Electronics}, \textit{7}(10), 892--903. \doilink{10.1038/s41928-024-01251-8}

\bibitem[Goos \& Savona(2024)]{goos2024} Goos, M., \& Savona, M. (2024). The governance of artificial intelligence: Harnessing opportunities and mitigating challenges. \textit{Research Policy}, \textit{53}(3), 104928. \doilink{10.1016/j.respol.2023.104928}

\bibitem[He et~al.(2025)]{he2025} He, Q., Wang, H., Zhang, Y., Chen, A., Fu, Y., Xue, G., Liu, K., Huang, S., Xu, Y., \& Yu, B. (2025). Two-dimensional materials based two-transistor-two-resistor synaptic kernel for efficient neuromorphic computing. \textit{Nature Communications}, \textit{16}(1). \doilink{10.1038/s41467-025-59815-x}

\bibitem[Herb \& Degen(2024)]{herb2024} Herb, K., \& Degen, C.~L. (2024). Quantum speed limit in quantum sensing. \textit{Physical Review Letters}, \textit{133}(21). \doilink{10.1103/physrevlett.133.210802}

\bibitem[Hsieh(2025)]{hsieh2025} Hsieh, C.~Y. (2025). Dynamical Landauer principle: Quantifying information transmission by thermodynamics. \textit{Physical Review Letters}, \textit{134}(5). \doilink{10.1103/physrevlett.134.050404}

\bibitem[Huang et~al.(2026)]{huang2026hd} Huang, Y., Rad, A.~J., Belkin, D., Ge, N., Joshua Yang, J., Hu, M., \& Xia, Q. (2026). Hyperdimensional in-memory computing with analogue memristive crossbar arrays. \textit{Nature Communications}, \textit{17}(1). \doilink{10.1038/s41467-026-76067-5}

\bibitem[Jeon et~al.(2021)]{jeon2021rectify} Jeon, K., Kim, J., Ryu, J.~J., Yoo, S.~J., Song, C., Yang, M.~K., Jeong, D.~S., \& Kim, G.~H. (2021). Self-rectifying resistive memory in passive crossbar arrays. \textit{Nature Communications}, \textit{12}(1). \doilink{10.1038/s41467-021-23180-2}

\bibitem[Jin et~al.(2026)]{jin2026} Jin, Y., Zheng, Y., Ni, J., Feng, C., Ren, K., \& Sun, Z. (2026). Spatiotemporal characteristics of water consumption induced by cooling and electricity use of data centers in China. \textit{Journal of Cleaner Production}, \textit{584}, 149874. \doilink{10.1016/j.jclepro.2026.149874}

\bibitem[Jones(2024)]{jones2024} Jones, C.~I. (2024). The AI dilemma: Growth versus existential risk. \textit{American Economic Review: Insights}, \textit{6}(4), 575--590. \doilink{10.1257/aeri.20230570}

\bibitem[Jones(2026)]{jones2026} Jones, C.~I. (2026). AI and our economic future. \textit{Journal of Economic Perspectives}, \textit{40}(3), 3--22. \doilink{10.1257/jep.20261505}

\bibitem[Jung et~al.(2022)]{jung2022} Jung, S., Lee, H., Myung, S., Kim, H., Yoon, S.~K., Kwon, S.-W., Ju, Y., Kim, M., Yi, W., Han, S., Kwon, B., Seo, B., Lee, K., Koh, G.-H., Lee, K., Song, Y., Choi, C., Ham, D., \& Kim, S.~J. (2022). A crossbar array of magnetoresistive memory devices for in-memory computing. \textit{Nature}, \textit{601}(7892), 211--216. \doilink{10.1038/s41586-021-04196-6}

\bibitem[Kang et~al.(2025)]{kang2025} Kang, T., Park, J., Lee, S.~Y., Jung, H., Jeon, J., Kim, Y.~H., \& Lee, S. (2025). High-$\kappa$ dielectric van der Waals integration on 2D semiconductors for three-dimensional complementary logic systems. \textit{Nature Communications}, \textit{16}(1). \doilink{10.1038/s41467-025-66770-0}

\bibitem[Konopik et~al.(2023)]{konopik2023} Konopik, M., Korten, T., Lutz, E., \& Linke, H. (2023). Fundamental energy cost of finite-time parallelizable computing. \textit{Nature Communications}, \textit{14}(1). \doilink{10.1038/s41467-023-36020-2}

\bibitem[Lam et~al.(2026)]{lam2026} Lam, B., Yu, Y.~M., Nam, H., Ni, H.-C., Chatterjee, S., Rakheja, S., Zuo, J.-M., \& Cao, Q. (2026). Monolithic three-dimensional integration of silicon transistors. \textit{Nature}, \textit{654}(8119), 652--659. \doilink{10.1038/s41586-026-10496-6}

\bibitem[Lan et~al.(2026)]{lan2026} Lan, H.~Y., Yang, S.~H., Cho, Y., Tan, Y., Cai, J., Sun, Z., Li, C., Huang, L.~Y., Wan, Y., Li, L.~J., Beechem, T., Appenzeller, J., \& Chen, Z. (2026). Scaling two-dimensional semiconductor nanoribbons for high-performance electronics. \textit{Nature Communications}, \textit{17}(1). \doilink{10.1038/s41467-026-74342-z}

\bibitem[Landi \& Paternostro(2021)]{landi2021} Landi, G.~T., \& Paternostro, M. (2021). Irreversible entropy production: From classical to quantum. \textit{Reviews of Modern Physics}, \textit{93}(3). \doilink{10.1103/revmodphys.93.035008}

\bibitem[Leduc \& Liu(2024)]{leduc2024} Leduc, S., \& Liu, Z. (2024). Automation, bargaining power, and labor market fluctuations. \textit{American Economic Journal: Macroeconomics}, \textit{16}(4), 311--349. \doilink{10.1257/mac.20220181}

\bibitem[Lee et~al.(2025)]{lee2025} Lee, J.~H., Kim, J.~Y., Lee, H.~J., Choi, S.~J., Lee, Y.~J., \& Jang, H.~W. (2025). Beyond the silicon plateau: A convergence of novel materials for transistor evolution. \textit{Nano-Micro Letters}, \textit{18}(1). \doilink{10.1007/s40820-025-01898-8}

\bibitem[Li et~al.(2023)]{li2023} Li, Y., Tang, J., Gao, B., Yao, J., Fan, A., Yan, B., Yang, Y., Xi, Y., Li, Y., Li, J., Sun, W., Du, Y., Liu, Z., Zhang, Q., Qiu, S., Li, Q., Qian, H., \& Wu, H. (2023). Monolithic three-dimensional integration of RRAM-based hybrid memory architecture for one-shot learning. \textit{Nature Communications}, \textit{14}(1). \doilink{10.1038/s41467-023-42981-1}

\bibitem[Manzano et~al.(2024)]{manzano2024} Manzano, G., Kardeş, G., Roldán, É., \& Wolpert, D.~H. (2024). Thermodynamics of computations with absolute irreversibility, unidirectional transitions, and stochastic computation times. \textit{Physical Review X}, \textit{14}(2). \doilink{10.1103/physrevx.14.021026}

\bibitem[Mirhoseini et~al.(2021)]{mirhoseini2021} Mirhoseini, A., Goldie, A., Yazgan, M., Jiang, J.~W., Songhori, E., Wang, S., Lee, Y.~J., Johnson, E., Pathak, O., Nova, A., Pak, J., Tong, A., Srinivasa, K., Hang, W., Tuncer, E., Le, Q.~V., Laudon, J., Ho, R., Carpenter, R., \& Dean, J. (2021). A graph placement methodology for fast chip design. \textit{Nature}, \textit{594}(7862), 207--212. \doilink{10.1038/s41586-021-03544-w}

\bibitem[Motta et~al.(2025)]{motta2025} Motta, M., Mezzacapo, A., \& Guarnieri, G. (2025). Nonequilibrium thermodynamics of precision through a quantum-Centric computation. \textit{Physical Review Letters}, \textit{135}(18). \doilink{10.1103/nrzn-h5ph}

\bibitem[Ness et~al.(2022)]{ness2022} Ness, G., Alberti, A., \& Sagi, Y. (2022). Quantum speed limit for states with a bounded energy spectrum. \textit{Physical Review Letters}, \textit{129}(14). \doilink{10.1103/physrevlett.129.140403}

\bibitem[Nordhaus(2021)]{nordhaus2021} Nordhaus, W.~D. (2021). Are we approaching an economic singularity? information technology and the future of economic growth. \textit{American Economic Journal: Macroeconomics}, \textit{13}(1), 299--332. \doilink{10.1257/mac.20170105}

\bibitem[Noy \& Zhang(2023)]{noy2023} Noy, S., \& Zhang, W. (2023). Experimental evidence on the productivity effects of generative artificial intelligence. \textit{Science}, \textit{381}(6654), 187--192. \doilink{10.1126/science.adh2586}

\bibitem[Pal et~al.(2024)]{pal2024} Pal, A., Chavan, T., Jabbour, J., Cao, W., \& Banerjee, K. (2024). Three-dimensional transistors with two-dimensional semiconductors for future CMOS scaling. \textit{Nature Electronics}, \textit{7}(12), 1147--1157. \doilink{10.1038/s41928-024-01289-8}

\bibitem[Pendurthi et~al.(2024)]{pendurthi2024} Pendurthi, R., Sakib, N.~U., Sadaf, M.~U.~K., Zhang, Z., Sun, Y., Chen, C., Jayachandran, D., Oberoi, A., Ghosh, S., Kumari, S., Stepanoff, S.~P., Somvanshi, D., Yang, Y., Redwing, J.~M., Wolfe, D.~E., \& Das, S. (2024). Monolithic three-dimensional integration of complementary two-dimensional field-effect transistors. \textit{Nature Nanotechnology}, \textit{19}(7), 970--977. \doilink{10.1038/s41565-024-01705-2}

\bibitem[Pintus et~al.(2024)]{pintus2024} Pintus, P., Soltani, M., \& Moody, G. (2024). Cryogenic optical data link for superconducting circuits. \textit{Nature Photonics}, \textit{18}(4), 306--308. \doilink{10.1038/s41566-024-01417-y}

\bibitem[Rasch et~al.(2023)]{rasch2023} Rasch, M.~J., Mackin, C., Le Gallo, M., Chen, A., Fasoli, A., Odermatt, F., Li, N., Nandakumar, S.~R., Narayanan, P., Tsai, H., Burr, G.~W., Sebastian, A., \& Narayanan, V. (2023). Hardware-aware training for large-scale and diverse deep learning inference workloads using in-memory computing-based accelerators. \textit{Nature Communications}, \textit{14}(1). \doilink{10.1038/s41467-023-40770-4}

\bibitem[Renner et~al.(2024)]{renner2024} Renner, A., Sheldon, F., Zlotnik, A., Tao, L., \& Sornborger, A. (2024). The backpropagation algorithm implemented on spiking neuromorphic hardware. \textit{Nature Communications}, \textit{15}(1). \doilink{10.1038/s41467-024-53827-9}

\bibitem[Romera-Paredes et~al.(2023)]{romeraparedes2023} Romera-Paredes, B., Barekatain, M., Novikov, A., Balog, M., Kumar, M.~P., Dupont, E., Ruiz, F.~J.~R., Ellenberg, J.~S., Wang, P., Fawzi, O., Kohli, P., \& Fawzi, A. (2023). Mathematical discoveries from program search with large language models. \textit{Nature}, \textit{625}(7995), 468--475. \doilink{10.1038/s41586-023-06924-6}

\bibitem[Schuman et~al.(2022)]{schuman2022} Schuman, C.~D., Kulkarni, S.~R., Parsa, M., Mitchell, J.~P., Date, P., \& Kay, B. (2022). Opportunities for neuromorphic computing algorithms and applications. \textit{Nature Computational Science}, \textit{2}(1), 10--19. \doilink{10.1038/s43588-021-00184-y}

\bibitem[Sherry \& Thompson(2021)]{sherry2021} Sherry, Y., \& Thompson, N.~C. (2021). How fast do algorithms improve? \textit{Proceedings of the IEEE}, \textit{109}(11), 1768--1777. \doilink{10.1109/JPROC.2021.3107219}

\bibitem[Shimizu et~al.(2026)]{shimizu2026} Shimizu, T., Chida, K., Yamahata, G., \& Nishiguchi, K. (2026). Thermodynamic constraints in dynamic random-Access memory cells: Experimental verification of energy efficiency limits in information erasure. \textit{Physical Review Letters}, \textit{136}(11). \doilink{10.1103/1sgm-dhys}

\bibitem[Tremblay et~al.(2022)]{tremblay2022} Tremblay, M.~A., Delfosse, N., \& Beverland, M.~E. (2022). Constant-Overhead quantum error correction with thin planar connectivity. \textit{Physical Review Letters}, \textit{129}(5). \doilink{10.1103/physrevlett.129.050504}

\bibitem[Van Vu \& Saito(2022)]{vanvu2022} Van Vu, T., \& Saito, K. (2022). Finite-Time quantum Landauer principle and quantum coherence. \textit{Physical Review Letters}, \textit{128}(1). \doilink{10.1103/physrevlett.128.010602}

\bibitem[Varnava(2022)]{varnava2022} Varnava, C. (2022). Extreme-ultraviolet lithography packs more transistors on chip. \textit{Nature Electronics}, \textit{5}(7), 406--406. \doilink{10.1038/s41928-022-00814-x}

\bibitem[Wang et~al.(2023)]{wang2023} Wang, H., Fu, T., Du, Y., Gao, W., Huang, K., Liu, Z., Chandak, P., Liu, S., Van Katwyk, P., Deac, A., Anandkumar, A., Bergen, K., Gomes, C.~P., Ho, S., Kohli, P., Lasenby, J., Leskovec, J., Liu, T.~Y., Manrai, A., \ldots\ Zitnik, M. (2023). Scientific discovery in the age of artificial intelligence. \textit{Nature}, \textit{620}(7972), 47--60. \doilink{10.1038/s41586-023-06221-2}

\bibitem[Wang et~al.(2022)]{wang2022optical} Wang, T., Ma, S.~Y., Wright, L.~G., Onodera, T., Richard, B.~C., \& McMahon, P.~L. (2022). An optical neural network using less than 1 photon per multiplication. \textit{Nature Communications}, \textit{13}(1). \doilink{10.1038/s41467-021-27774-8}

\bibitem[Wolpert et~al.(2024)]{wolpert2024} Wolpert, D.~H., Korbel, J., Lynn, C.~W., Tasnim, F., Grochow, J.~A., Kardeş, G., Aimone, J.~B., Balasubramanian, V., De Giuli, E., Doty, D., Freitas, N., Marsili, M., Ouldridge, T.~E., Richa, A.~W., Riechers, P., Roldán, É., Rubenstein, B., Toroczkai, Z., \& Paradiso, J. (2024). Is stochastic thermodynamics the key to understanding the energy costs of computation?. \textit{Proceedings of the National Academy of Sciences}, \textit{121}(45). \doilink{10.1073/pnas.2321112121}

\bibitem[Xiao et~al.(2025)]{xiao2025} Xiao, C., Cai, J., Zhao, W., Lin, B., Zeng, G., Zhou, J., Zheng, Z., Han, X., Liu, Z., \& Sun, M. (2025). Densing law of LLMs. \textit{Nature Machine Intelligence}, \textit{7}(11), 1823--1833. \doilink{10.1038/s42256-025-01137-0}

\bibitem[Xu et~al.(2021)]{xu2021} Xu, J., McPartlon, M., \& Li, J. (2021). Improved protein structure prediction by deep learning irrespective of co-evolution information. \textit{Nature Machine Intelligence}, \textit{3}(7), 601--609. \doilink{10.1038/s42256-021-00348-5}

\bibitem[Xu et~al.(2023)]{xu2023qec} Xu, Q., Zheng, G., Wang, Y.~X., Zoller, P., Clerk, A.~A., \& Jiang, L. (2023). Autonomous quantum error correction and fault-tolerant quantum computation with squeezed cat qubits. \textit{npj Quantum Information}, \textit{9}(1). \doilink{10.1038/s41534-023-00746-0}

\bibitem[Yin et~al.(2026)]{yin2026} Yin, B., Gevorgyan, H., Onural, D., Zhang, B., Khilo, A., Popović, M.~A., \& Stojanović, V.~M. (2026). A fully packaged cryogenic optical transmitter directly interfaced with a superconducting chip. \textit{Nature Electronics}, \textit{9}(1), 78--83. \doilink{10.1038/s41928-025-01505-z}

\bibitem[Youssefi et~al.(2021)]{youssefi2021} Youssefi, A., Shomroni, I., Joshi, Y.~J., Bernier, N.~R., Lukashchuk, A., Uhrich, P., Qiu, L., \& Kippenberg, T.~J. (2021). A cryogenic electro-optic interconnect for superconducting devices. \textit{Nature Electronics}, \textit{4}(5), 326--332. \doilink{10.1038/s41928-021-00570-4}

\bibitem[Zhao et~al.(2026)]{zhao2026} Zhao, H., Wei, X., Shang, J., Geng, Y., Chen, K., Cao, Z., Zhang, Y., Jiang, S., Zhang, X., Zhang, Z., \& Zhang, Y. (2026). Gate-level three-dimensional integration of two-dimensional logic cells. \textit{Nature Communications}, \textit{17}(1), 10585. \doilink{10.1038/s41467-026-77530-z}

\bibitem[Zhen et~al.(2021)]{zhen2021bit} Zhen, Y.~Z., Egloff, D., Modi, K., \& Dahlsten, O. (2021). Universal bound on energy cost of bit reset in finite time. \textit{Physical Review Letters}, \textit{127}(19). \doilink{10.1103/physrevlett.127.190602}

\bibitem[Zhou et~al.(2023)]{zhou2023} Zhou, Y., Tong, L., Chen, Z., Tao, L., Pang, Y., \& Xu, J.~B. (2023). Contact-engineered reconfigurable two-dimensional Schottky junction field-effect transistor with low leakage currents. \textit{Nature Communications}, \textit{14}(1). \doilink{10.1038/s41467-023-39705-w}

\bibitem[Zota et~al.(2024)]{zota2024} Zota, C., Ferraris, A., Cha, E., Prathapan, M., Mueller, P., \& Leobandung, E. (2024). Energy-efficient computing at cryogenic temperatures. \textit{Nature Electronics}, \textit{7}(11), 966--974. \doilink{10.1038/s41928-024-01278-x}

\end{thebibliography}
\end{document}